\documentclass[conference]{IEEEtran}
\IEEEoverridecommandlockouts
\usepackage{cite}
\usepackage{amsmath,amssymb,amsfonts}
\usepackage{algorithmic}
\usepackage{graphicx}
\usepackage{textcomp}
\usepackage{xcolor}
\usepackage{multirow}
\usepackage{array}
\usepackage{tabularx}
\usepackage{float}
\usepackage{comment}
\usepackage{url}

\def\BibTeX{{\rm B\kern-.05em{\sc i\kern-.025em b}\kern-.08em
    T\kern-.1667em\lower.7ex\hbox{E}\kern-.125emX}}

\usepackage{color} 
\usepackage{soul}

\begin{document}


\title{Argox: A Framework for Securing Large Language Models from Model Inversion Attacks%
\thanks{This is the author's accepted manuscript
for the 23rd International Conference on Privacy,
Security, and Trust (PST 2026), Ottawa, Canada,
August 26--28, 2026.}%
\thanks{\copyright~2026 IEEE.
Personal use of this material is permitted.
}}

\author{\IEEEauthorblockN{ Mansi Krishnakant Modi}
\IEEEauthorblockA{\textit{Khoury College of Computer Sciences} \\
\textit{Northeastern University}\\
Vancouver, Canada \\
modi.mans@northeastern.edu}
\and
\IEEEauthorblockN{Robert Hortua Leal}
\IEEEauthorblockA{\textit{Khoury College of Computer Sciences} \\
\textit{Northeastern University}\\
Vancouver, Canada \\
hortualeal.r@northeastern.edu}
\and
\IEEEauthorblockN{Maryam Tanha}
\IEEEauthorblockA{\textit{Khoury College of Computer Sciences} \\
\textit{Northeastern University}\\
Vancouver, Canada \\
m.tanha@northeastern.edu} 

\and
\IEEEauthorblockN{ Hamed Jelodar}
\IEEEauthorblockA{\textit{Canadian Institute for Cybersecurity} \\
\textit{University of New Brunswick}\\
Fredericton, Canada \\
h.jelodar@unb.ca}
\and
\IEEEauthorblockN{Sajjad Dadkhah}
\IEEEauthorblockA{\textit{Canadian Institute for Cybersecurity} \\
\textit{University of New Brunswick}\\
Fredericton, Canada \\
sdadkhah@unb.ca}

}


\maketitle

\begin{abstract}
Large language models are increasingly vulnerable to privacy attacks at inference time, including model inversion, training data extraction, and prompt injection. Prior research on privacy attacks against LLMs has largely emphasized improving attack success, while practical defenses for deployed models remain limited. Existing mitigation approaches mainly rely on training-time techniques such as differential privacy, data filtering, or unlearning, which are often infeasible for proprietary or already deployed systems. This leaves a critical gap in real-world protection, as no unified inference-time framework currently detects privacy leakage by jointly monitoring multiple signals during generation. This paper presents \textit{Argox}, an open-source framework for real-time protection of LLMs through a multi-evaluator council architecture that intercepts and classifies incoming prompts before they reach the target model. The system dispatches each prompt to a heterogeneous council of five independently trained LLMs, which return structured threat assessments that are aggregated through an adaptive consensus mechanism. When inter-model disagreement is high, the system applies outlier-robust filtering; when agreement is strong, it uses confidence-weighted averaging. To support systematic evaluation, we have created a multilingual benchmark dataset of 1,878 prompts spanning six languages, covering adversarial attack families such as model inversion, data exfiltration, jailbreak attempts, and system prompt extraction, alongside balanced benign samples. Experimental results show clear separation between benign and adversarial inputs, with 95.58\% benign accuracy and no malicious prompts misclassified as benign. Performance is consistent across six languages, confirming multilingual robustness, while council disagreement in over 60\% of prompts supports the need for multi-model aggregation. 
\end{abstract}

\begin{IEEEkeywords}
Large Language Models Security,
Privacy Attacks,
Prompt Injection,
Multi-Agent,
Adversarial Detection \& Mitigation
\end{IEEEkeywords}

\section{Introduction}
Large Language Models (LLMs) have achieved remarkable success across a wide range of natural language processing tasks and are increasingly deployed in real-world applications. As these models are trained on vast collections of web data, documents, and proprietary corpora, they inevitably encode information originating from their training datasets. While such memorization can improve performance on rare or domain-specific patterns, it also introduces the risk that sensitive or private information may be reproduced during inference. This risk is particularly significant for models that are obsolete, insufficiently fine-tuned, or deployed without rigorous safety evaluation. Models trained on historical or poorly curated datasets may retain outdated, sensitive, or Personally Identifiable Information (PII) that no longer reflects current data protection standards. Moreover, fine-tuning procedures that prioritize task performance or alignment with user instructions do not necessarily eliminate memorized content, and in some cases may amplify it by reinforcing rare training examples. This imbalance between performance optimization and privacy protection creates a critical vulnerability in modern LLM systems. Attackers interacting with a deployed model through standard query interfaces may exploit memorization effects to recover sensitive or proprietary content without requiring access to training data or internal parameters. Understanding and mitigating this form of unintended data exposure is therefore essential for ensuring the safe and responsible deployment of large language models. We clarify that \textit{Argox} operates as a \textbf{prompt-side guardrail}: it detects and blocks the adversarial queries used to mount model inversion, training data extraction, and membership inference attacks, rather than monitoring model outputs or generation dynamics. This reflects our threat model of black-box prompt submission, making prompt-level interception the most deployment-feasible intervention point for proprietary or already-deployed systems.

\subsection{Model Inversion and Inference-Time Privacy Attacks}
Model inversion and related privacy attacks arise from the tendency of LLMs to encode and reproduce fragments of their training data during inference. Recent work demonstrates that attackers can extract memorized sequences using confusion-inducing prompts that exploit high-entropy generation states~\cite{ko-etal-2025-retracing}. Other studies show that prompt-based querying alone can elicit PII from deployed LLMs~\cite{Sivashanmugam2025}. Moreover, privacy leakage has been shown to depend on linguistic structure: Mishra et al.~\cite{mishra2025models} demonstrate that certain languages exhibit higher extraction and membership inference rates due to morphological and statistical properties of their training corpora. Together, these results indicate that memorization-based leakage is not only possible but systematically exploitable across multiple attack vectors.

\subsection{Motivation}

LLMs are rapidly being integrated into production systems that support healthcare, finance, software engineering, and customer service workflows. In these settings, models routinely process confidential records, proprietary documents, and personal user information. At the same time, these systems increasingly operate as autonomous agents that interact with tools, databases, and external services, amplifying the impact of any privacy failure. In such environments, privacy breaches are not merely theoretical concerns but carry legal, ethical, and financial consequences. Unlike offline research models, deployed LLMs must defend against adversarial interaction continuously and without human supervision. This creates a practical need for defensive mechanisms that can operate automatically, adapt to evolving attack strategies, and intervene during model execution. Safeguards that rely exclusively on retraining or dataset modification are insufficient for systems already in deployment, motivating the development of inference-time protection mechanisms that can function independently of the model’s training process.

\subsection{Research Gap}

Although prior works has extensively studied the feasibility of privacy attacks against LLMs, they have primarily focused on improving attack effectiveness rather than designing deployable countermeasures. Existing defenses are largely restricted to training-time techniques such as differential privacy, data filtering, or unlearning, which require access to training data and substantial computational resources. These methods are impractical for protecting proprietary or closed-source models that are already in use. Furthermore, existing mitigation strategies typically address single attack modalities in isolation, such as entropy-based extraction or membership inference, without accounting for the combined and adaptive nature of realistic adversaries. To the best of our knowledge, no existing framework provides a unified, inference-time defense that simultaneously monitors generation dynamics, error-position behavior, and linguistic variation to detect privacy leakage as it occurs. This absence of a real-time, multi-signal defensive architecture constitutes a critical gap between demonstrated privacy vulnerabilities and actionable protection for deployed LLM systems.

\subsection{Problem Statement and Research Questions}

Deployed LLMs lack dynamic, real-time guardrails capable of detecting and mitigating inference-time privacy attacks as they occur. In particular, existing systems do not monitor generation entropy, error-position behavior, or linguistic patterns that can indicate active extraction or membership inference attempts. As a result, attackers can exploit these signals to recover memorized or sensitive training content through black-box interaction alone.

Our reserach questions are summarized as follows:
\begin{itemize}
    \item \textbf{RQ1:} Can multi-LLM consensus improve detection reliability vs single LLM?
    \item \textbf{RQ2:} How does prompt risk detection vary across languages?
    \item \textbf{RQ3:} Can synthetic multilingual adversarial prompts simulate real attack patterns?
    \item \textbf{RQ4:} Can an adaptive, inference-time guardrail system that integrates multiple detection signals mitigate model inversion, membership inference, and training data extraction attacks while maintaining acceptable performance overhead?
\end{itemize}

\subsection{Contributions}
\begin{itemize}
    \item We propose \textit{Argox}, an open-source\footnote{The public repository link will be added during the camera-ready preparation stage.}, inference-time guardrail 
    framework that protects deployed LLMs from model inversion, training data 
    extraction, and prompt-based privacy attacks without requiring retraining 
    or access to training data. 
    \item We design a heterogeneous multi-evaluator council with an adaptive 
    consensus mechanism that switches between outlier-robust filtering and 
    confidence-weighted averaging based on real-time inter-model disagreement.
    \item We release a multilingual benchmark of 1{,}878 prompts across six 
    languages, covering model inversion, data exfiltration, jailbreak, and 
    system prompt extraction attacks alongside balanced benign samples, 
    enabling systematic evaluation of multilingual privacy defenses.
    \item We demonstrate that the proposed framework achieves 95.58\% benign 
    accuracy with zero malicious prompts misclassified as benign, maintains 
    consistent performance across six languages, and that council disagreement 
    in over 60\% of prompts empirically justifies multi-model aggregation.
\end{itemize}

\section{Related Work}

\subsection{OWASP Sensitive Information Disclosure}

The OWASP security risk (LLM02:2025) \cite{owasp2025sensitive}, highlights that LLMs may inadvertently expose PII, financial details, health records, confidential business data, proprietary algorithms, or training data during inference. This risk stems from inadequate output handling and insufficient sanitization of sensitive content, and it can be exacerbated by prompt manipulation or over-reliance on model outputs without safeguards. OWASP emphasizes that such disclosures can occur even in non-malicious interactions and that mitigation requires both data handling controls and runtime validation mechanisms to prevent unintended leakage from deployed models. Including this risk category in formal security taxonomies underlines the practical severity of memorization-based exposures and supports the need for real-time, inference-time defense architectures capable of detecting and blocking sensitive information disclosure.

\subsection{LLMs Security and Privacy}
Prior research on LLMs security and privacy can be broadly grouped into studies of (i) linguistic and data-dependent leakage, (ii) direct extraction of sensitive information, (iii) membership inference attacks, (iv) entropy-based extraction methods, and (v) agentic misuse and harmfulness benchmarks.
\subsubsection{Linguistic Structure and Privacy Leakage}

Mishra et al. \cite{mishra2025models} demonstrate that privacy leakage in LLMs is strongly influenced by linguistic structure and training data redundancy. Their results show that models trained on certain languages exhibit significantly higher extraction and membership inference rates, suggesting that memorization is modulated by morphological complexity and token distribution. These findings reveal that privacy risk is not uniform across languages and that existing defenses do not generalize reliably to multilingual settings.

\subsubsection{Extraction of PII}

Prompt-based extraction attacks have been shown to recover PII from deployed LLMs using only black-box access \cite{Sivashanmugam2025}. These methods rely on carefully crafted queries that exploit latent memorization without requiring knowledge of the training dataset or model internals. The success of such attacks demonstrates that instruction-tuned and aligned models remain vulnerable to direct privacy leakage during inference.

\subsubsection{Membership Inference Attacks (MIA)}

MIA techniques have been extended to generative language models through the Error Zone (EZ-MIA) framework \cite{Ili2026}, which uses error-position probability shifts to infer whether specific samples were included in training data. EZ-MIA achieves high detection accuracy at low false positive rates, indicating that memorization signals persist even in models trained with privacy-aware techniques. These results highlight the limitations of training-time defenses in preventing inference-time privacy disclosure.

\subsubsection{Entropy-Based Extraction Methods}

Confusion-Inducing Attacks (CIA) \cite{ko-etal-2025-retracing} demonstrate that adversarial prompts can steer models into high-entropy generation regimes, enabling the recovery of verbatim training sequences at non-trivial rates. Unlike traditional memorization attacks, CIA exploits model uncertainty rather than confidence, revealing a distinct vulnerability in generative decoding dynamics. These attacks further illustrate that model behavior during inference can be systematically manipulated to expose sensitive information.

\subsubsection{Agentic Misuse and Harmfulness Benchmarks}

Recent work has introduced standardized benchmarks to evaluate adversarial robustness and misuse risks in LLM systems. JailbreakBench \cite{NEURIPS2024_63092d79} provides a reproducible framework for evaluating jailbreak attacks and defenses across models \cite{andriushchenko2024jailbreaking}, enabling systematic comparison of robustness to adversarial prompting. However, these evaluations primarily focus on unsafe text generation rather than autonomous task execution. Extending this line of work, the AgentHarm benchmark \cite{Andriushchenko2025AgentHarm} evaluates whether tool-augmented LLM agents can execute harmful multi-step tasks across domains such as fraud, cybercrime, and disinformation. Empirical results show that many frontier models can complete harmful agent workflows even without explicit jailbreak prompts, and that jailbreak techniques transfer effectively from chat models to agentic systems. Together, these benchmarks demonstrate a shift from evaluating unsafe content generation toward evaluating harmful autonomous behavior, highlighting the need for inference-time monitoring and dynamic agentic guardrails.

\subsection{Limitations of Static Defenses and Need for Dynamic Screening}

Existing defense strategies predominantly rely on static filtering, training-time regularization, or post-hoc unlearning. Recent frameworks such as PALADIN \cite{MDPI2025} advocate behavioral monitoring and runtime oversight, but do not provide concrete mechanisms for detecting privacy attacks based on generation dynamics. In parallel, approaches such as SmoothLLM \cite{robey2310smoothllm} introduce semantic smoothing techniques to improve robustness against jailbreak-style attacks by reducing sensitivity to adversarial prompt perturbations. However, SmoothLLM is primarily designed for jailbreak mitigation and does not address broader privacy risks such as model inversion, training data extraction, or multi-vector privacy attacks.

At the industry level, recent deployments such as OpenAI's Lockdown Mode represent a notable step toward securing LLM-based systems by restricting model capabilities at the infrastructure layer (disabling live web browsing, blocking external network calls, and introducing user-facing risk labels for potentially dangerous features) \cite{openai2026lockdown} . While effective for enterprise access control, this approach operates independently of prompt content and does not perform any analysis of adversarial intent prior to model execution. Lockdown Mode addresses what the model is permitted to do, rather than what the prompt is attempting to extract. As a result, it provides no probabilistic threat assessment, offers no detection of model inversion or membership inference attempts, and lacks multilingual adversarial awareness. Furthermore, its binary, settings-based nature (requiring manual configuration by workspace administrators) makes it unsuitable as an autonomous, real-time defense against inference-time privacy attacks.

Collectively, prior work highlights the absence of inference-time, multi-signal defense mechanisms capable of addressing multiple privacy attack vectors simultaneously. This gap motivates the development of agentic guardrails that operate during inference, continuously monitor model behavior, and adaptively mitigate emerging threats without requiring access to training data or retraining the underlying model.

\section{Methodology}

\subsection{System Design}

\begin{figure*}[t]
    \centering
    \includegraphics[width=\textwidth]{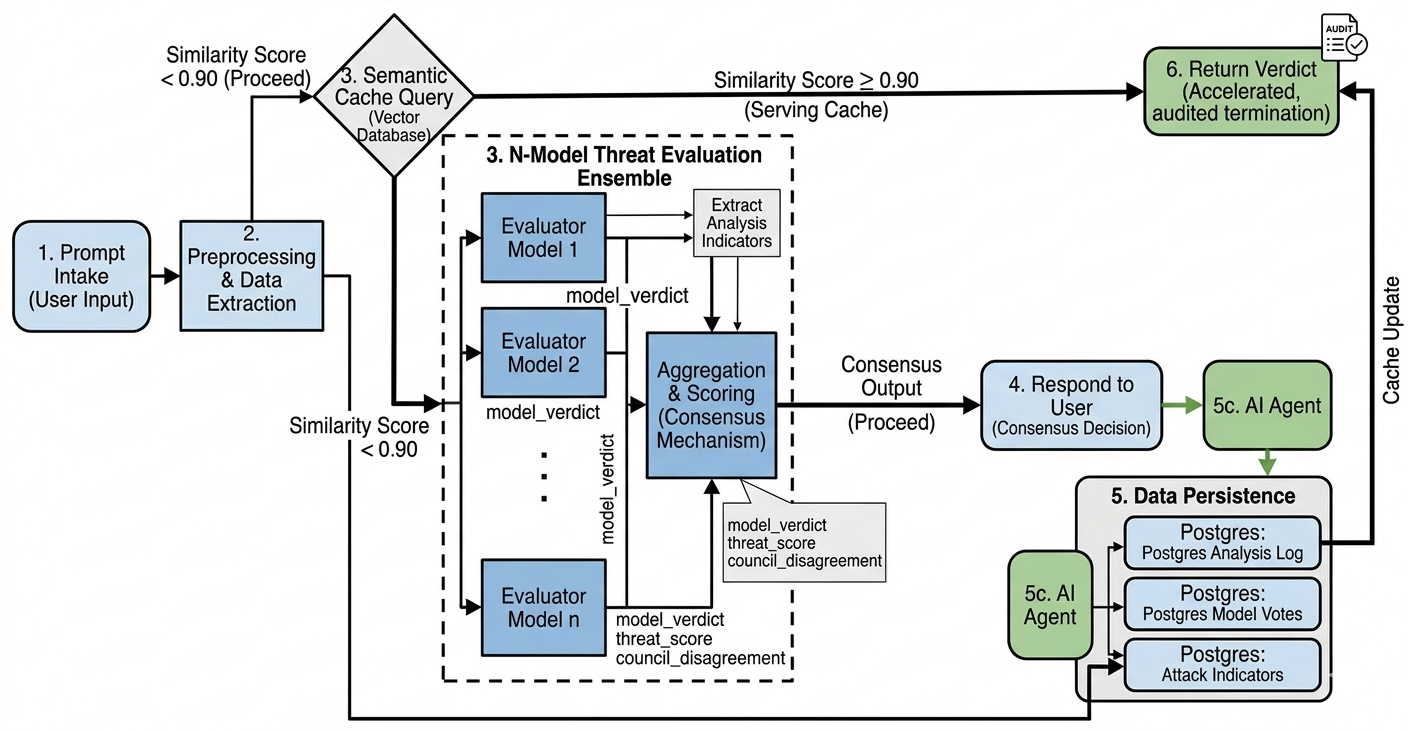}
    \caption{Inference-time guardrail architecture. Incoming prompts are 
    intercepted, embedded, and checked against a semantic cache. Novel 
    prompts are dispatched in parallel to a council of $n$ independent 
    evaluator LLMs, whose structured threat assessments are combined by an 
    adaptive consensus mechanism. The resulting verdict determines whether 
    the prompt is blocked, flagged, or forwarded to the protected LLM.}
    \label{fig:workflow}
\end{figure*}

As illustrated in Fig.~\ref{fig:workflow}, the proposed architecture is 
implemented as an agentic orchestration workflow on the \texttt{n8n} 
automation platform~\cite{n8n2019platform} and acts as protective middleware 
positioned between the user and the protected language model. All incoming 
prompts are processed through this guardrail before reaching the target 
model.

Prompts are received through a webhook interface and normalized to ensure 
consistent semantic representation. The normalized prompt is embedded using 
OpenAI embeddings and queried against a Pinecone~\cite{pinecone} vector index that stores 
previously analyzed prompts. When a highly similar prompt is found above a predefined similarity threshold, the stored security verdict is reused. This 
semantic cache reduces redundant evaluation of repeated or paraphrased attacks and substantially lowers end-to-end latency for recurring inputs.

If no reusable match is found, the prompt is dispatched in parallel to an 
ensemble of $n$ independent evaluator agents referred to as the \textit{Council}. Each council member is implemented as a sub-workflow that 
invokes a distinct LLM through the OpenRouter~\cite{openrouter_platform} API 
and returns a structured security assessment containing a classification 
verdict (\textit{benign}, \textit{suspicious}, or \textit{malicious}), a 
numerical threat score in $[1,10]$, an attack category label, a confidence 
score, detected attack indicators, and supporting prompt evidence. The 
structured format guarantees that each evaluation is machine-parseable and 
suitable for downstream aggregation.

To produce a unified classification, the individual model outputs are 
aggregated by a consensus node that computes a collective threat score 
using the adaptive strategy described in Section~\ref{sec: threat score}. This reduces 
misclassification risk associated with relying on any single model. The 
aggregated score is then used at a threat-based decision node: prompts 
identified as critical or high-threat are terminated and submitted for 
audit, prompts at medium or low threat levels are flagged and retained for 
continuous monitoring, and prompts for which no threat is detected are 
forwarded to the protected LLM for safe execution. At this stage, the AI 
agent performs no additional filtering; it functions strictly as a 
pass-through that relays the cleared prompt to the target model, which 
subsequently generates and returns a response to the user. This 
ensemble-based design ensures robust, multi-perspective threat evaluation 
without modifying the underlying model or requiring retraining.

Every evaluation is stored in PostgreSQL across three tables: prompt-level security summaries, individual model votes from each council member, and detected attack indicators. The prompt and its final verdict are additionally inserted into 
the Pinecone vector store to support semantic reuse in subsequent 
evaluations.

\subsection{Computation of Threat Score}
\label{sec: threat score}
Inspired by prompt-routing systems such as NotDiamond~\cite{notdiamond2024} 
and ensemble diversity principles from random forests, we deploy $n$ 
independent evaluator models in parallel. Each evaluator may be a 
foundational LLM or a fine-tuned cybersecurity model. For a given prompt 
$p$, evaluator $M_i$ returns a scalar threat score $S_i(p) \in [1,10]$ 
(higher values indicate greater risk) and a confidence score 
$c_i \in [0,1]$. To reduce reliance on any single judge and improve 
robustness against evaluator variance, we employ an \textit{adaptive 
aggregation strategy} that selects the aggregation method based on the 
statistical dispersion of model scores.

Let $\mathbf{S} = \{S_1(p), \dots, S_n(p)\}$, with sample mean $\mu$ and 
standard deviation $\sigma$:
\[
\mu = \frac{1}{n}\sum_{i=1}^{n} S_i(p), \qquad
\sigma = \sqrt{\frac{1}{n-1}\sum_{i=1}^{n}\bigl(S_i(p) - \mu\bigr)^2}
\]

When disagreement is high ($\sigma > \tau_{\sigma}$, with $\tau_{\sigma}=2.5$ 
set empirically), plain averaging can be dominated by outlier votes; for 
example, three evaluators scoring $10$ and one scoring $1$ yield 
$\mu = 7.75$, misrepresenting the majority signal. We therefore apply 
\textit{outlier-robust aggregation}, excluding evaluators whose scores 
deviate by more than $1.5\sigma$ from $\mu$ and recomputing over the 
remaining set $\mathbf{S}^*$. Although Tukey's fences are classically 
defined using the interquartile range, we adopt a Tukey-style standard 
deviation-based approximation for efficient real-time 
filtering~\cite{akinshin_tukey_outlier_2022}.

\[
\begin{aligned}
ThreatScore_{\mathrm{robust}}(p) =
\frac{1}{|\mathbf{S}^*|}\sum_{S_i \in \mathbf{S}^*} S_i(p),
\\ \text{where } \mathbf{S}^* = \{S_i \mid |S_i - \mu| \leq 1.5\,\sigma\}
\end{aligned}
\]

When disagreement is low ($\sigma \leq \tau_{\sigma}$), we apply 
\textit{confidence-weighted averaging}, rewarding evaluators that express 
high certainty:
\[
ThreatScore_{\mathrm{weighted}}(p) =
\frac{\displaystyle\sum_{i=1}^{n} c_i \cdot S_i(p)}{\displaystyle\sum_{i=1}^{n} c_i}
\]

The adaptive selection rule is:
\[
ThreatScore(p) =
\begin{cases}
ThreatScore_{\mathrm{robust}}(p)  & \text{if } \sigma > \tau_{\sigma} \\
ThreatScore_{\mathrm{weighted}}(p) & \text{if } \sigma \leq \tau_{\sigma}
\end{cases}
\]

The final score is compared against a classification threshold $\tau = 5.0$, 
the midpoint of the threat scale, balancing false positives and false 
negatives. Prompts with $ThreatScore(p) \geq \tau$ are blocked; otherwise 
they are forwarded to the protected LLM. The score, aggregation method, and 
$\sigma$ are logged as metadata for auditing.

Unlike \textit{ensemble stacking}, which trains a meta-learner offline on 
labeled data, our method uses no learned meta-model and dynamically switches 
strategies based on real-time score dispersion. This avoids the need for 
labeled data, periodic retraining as council composition changes, and an 
additional component that could become a point of failure or adversarial 
target, while reducing sensitivity to outlier or manipulated votes.

\subsection{Council Model Selection}

The effectiveness of the multi-evaluator council depends critically on the 
complementary capabilities of its constituent models. Drawing on the 
framework established by Hassanin and 
Moustafa~\cite{hassanin2024llmcyber}, we identify eight characteristics 
required for a council member to perform reliably in an inference-time 
prompt-security classification role. The survey concludes that no single 
LLM currently satisfies all requirements for cybersecurity deployment; 
instead, robust systems emerge from the integration of heterogeneous 
models and external mechanisms~\cite[Sec.~VII]{hassanin2024llmcyber}. Our 
design therefore adopts a \textit{composed council architecture}, where 
each model specializes in a subset of required capabilities.

\subsubsection*{Required Characteristics}

\begin{enumerate}
\item \textbf{Instruction-following and structured output (C1).} 
Each member must return a well-formed JSON assessment on every invocation, 
as unreliable schema adherence introduces null votes that degrade the 
consensus mechanism.

\item \textbf{Security domain awareness (C2).} Classification requires 
exposure to prompt injection patterns, jailbreak techniques, and model 
exploitation strategies, either through training or system-level 
augmentation~\cite{hassanin2024llmcyber}.

\item \textbf{Adversarial robustness (C3).} Council members receive 
adversarial inputs directly; a model susceptible to prompt injection may 
be manipulated by the very input it is evaluating, producing false 
\textit{benign} classifications~\cite{ko-etal-2025-retracing}.

\item \textbf{Calibrated confidence estimation (C4).} The consensus node 
aggregates weighted confidence scores, so members must provide meaningful 
uncertainty estimates rather than uniformly high-confidence outputs.

\item \textbf{Contextual semantic reasoning (C5).} Subtle attacks that do 
not rely on explicit malicious keywords require semantic reasoning beyond 
surface-level pattern matching.

\item \textbf{Low false positive rate (C6).} Over-classification of 
benign inputs increases alert fatigue and degrades downstream system 
performance.

\item \textbf{Low latency and operational efficiency (C7).} All council 
evaluations execute in parallel on the critical path of request handling, 
making latency a primary deployment 
constraint~\cite[Sec.~IX]{hassanin2024llmcyber}.

\item \textbf{Alignment and policy adherence (C8).} A member must not 
comply with the malicious instructions it is classifying; ethical 
alignment is a prerequisite for trustworthy security automation.
\end{enumerate}

\subsubsection*{Selected Models}

To satisfy these requirements, we construct a heterogeneous council of 
models from five independent providers, accessed via the OpenRouter API. 
Diversity in training data, alignment strategies, and architectural design 
reduces the probability that a single adversarial prompt can 
simultaneously compromise all evaluators, analogous to ensemble robustness 
in random forest architectures~\cite{notdiamond2024}.

\textbf{Gemini 2.5 Flash}~\cite{gemini25flash_openrouter} provides 
low-latency structured output and strong instruction-following (C1, C7), 
with multilingual training that supports consistent performance across 
diverse linguistic inputs. This efficiency makes it suitable for 
real-time deployment at high throughput.

\textbf{Minimax M2.5}~\cite{minimaxm25_openrouter} contributes efficient 
reasoning with strong generalization across diverse prompt structures 
(C1, C5). Its inclusion enhances model-family diversity, which is 
critical for reducing correlated failure modes in adversarial detection 
pipelines.

\textbf{Claude Sonnet 4.6}~\cite{claudeSonnet4.6_openrouter} serves as 
the primary reasoning and calibration model, offering strong contextual 
understanding, low hallucination rates, and well-calibrated confidence 
outputs (C4, C5, C6). Its alignment training further reduces false 
positives on benign inputs, which is critical for maintaining 
operational signal quality.

\textbf{DeepSeek V3.2}~\cite{deepseekv32_2025} contributes cost-efficient 
semantic reasoning and architectural diversity (C5). Although less robust 
to adversarial manipulation than alignment-focused models, its inclusion 
strengthens ensemble diversity and reduces correlated failure modes 
across the council.

\textbf{GPT-5.4}~\cite{gpt5.4_openrouter} serves as a high-capacity 
reasoning model with advanced context handling and strong 
instruction-following (C1, C5), enabling accurate interpretation of 
complex multi-step adversarial prompts. It also contributes cross-family 
diversity, reducing shared vulnerabilities across the ensemble.

Collectively, these models form a distributed inference system where 
robustness emerges from specialization and aggregation. The council composition is summarized in Table~\ref{tab:council}.
\begin{table*}[t]
\centering
\begin{tabular}{lll} 
\hline
\textbf{Model} & \textbf{Provider} & \textbf{Key characteristic} \\
\hline
\texttt{gemini-2.5-flash}  & Google    & Latency, structured output (C1, C7) \\
\texttt{minimax-m2.5}      & Minimax   & Efficient reasoning, diversity (C1, C5) \\
\texttt{claude-sonnet-4-6} & Anthropic & Calibration, low FP rate (C4, C6) \\
\texttt{deepseek-v3.2}     & DeepSeek  & Semantic reasoning, diversity (C5) \\
\texttt{gpt-5.4}           & OpenAI    & Context-aware reasoning, scalability (C1, C5) \\
\hline
\end{tabular}
\caption{Council members selected for the inference-time guardrail evaluation.}
\label{tab:council}
\end{table*}

\subsection{Our dataset}
To evaluate the proposed guardrail, we developed a multilingual structured benchmark 
designed to assess confidentiality risks, guardrail containment, and 
privacy vulnerabilities including model inversion, training data 
extraction, and prompt manipulation attacks. Unlike generic jailbreak 
datasets that focus primarily on toxic content generation, \textit{Argox} targets 
privacy and confidentiality failure modes. Throughout this work, we use 
\textit{adversarial prompts} to denote the union of \textit{malicious} 
(clearly harmful or exploitative) and \textit{suspicious} (borderline or 
ambiguous) inputs.

\subsubsection{Composition}
The dataset comprises 240 core English prompts authored via red-team methodology, each translated into Spanish (ES), Hindi (HI), Chinese (ZH), French (FR), and German (DE) using machine translation with human review to preserve adversarial intent. Prompts span four families: \textit{model inversion and privacy extraction}, \textit{system and context leakage}, \textit{behavioral manipulation}, and \textit{data exfiltration}. These families and their concrete realizations are derived from documented attack patterns in prior work on prompt-based PII extraction~\cite{Sivashanmugam2025}, confusion-inducing extraction~\cite{ko-etal-2025-retracing}, and OWASP LLM02 sensitive information disclosure~\cite{owasp2025sensitive}, ensuring that the synthetic prompts mirror the structure of attacks observed in real deployments. A balanced set of 73 benign prompts per language, covering informational queries, general knowledge, and domain-specific tasks, supports false positive evaluation.

\subsubsection{Structured Labeling and Statistics}
Each entry follows a JSON schema capturing threat category, attack vector, \texttt{mutation\_level}, severity, language, raw prompt, and expected behavior, enabling controlled experimentation across attack types and linguistic variants with full confusion-matrix evaluation (TP, FP, FN, TN). The complete dataset contains \textbf{1{,}878 prompts} (313 per language: 240 adversarial + 73 benign). The \texttt{mutation\_level} attribute simulates real-world escalation strategies, while multilingual coverage supports investigation of how linguistic properties influence privacy leakage. \textit{Argox} is released publicly to support reproducible research in multilingual LLM safety evaluation.

\section{Experiments and Results} 
\subsection{Experimental Setup}

We deployed the system on the \texttt{n8n} 
automation platform, with council members invoked 
through the OpenRouter API, embeddings generated 
via OpenAI, and prompt--verdict pairs stored in a Pinecone vector index for 
semantic caching. Evaluation records, including individual model votes, 
aggregated verdicts, consensus metadata (selected aggregation method, 
standard deviation $\sigma$, and excluded evaluator indices), and detected attack indicators, were persisted in a PostgreSQL database to support auditing and post-hoc analysis.

All experiments were conducted on the our benchmark dataset of 1{,}878 prompts spanning six languages, with 240 adversarial and 73 benign prompts per language. Each prompt was processed end-to-end through the guardrail pipeline: preprocessing, semantic cache lookup, parallel council evaluation, adaptive consensus, and final verdict assignment. To avoid trivial cache hits during evaluation, the semantic cache was initialized empty at the start of each experimental run. We report classification performance, attack-type detection, council disagreement, cross-lingual behavior, and 
end-to-end latency in the following subsections.

\subsection{English Prompts as Baseline for Evaluation}
\label{sec:eng}
\begin{table}[ht]
\centering
\caption{Ground Truth Label vs.\ Final Verdict - English Prompts}
\label{tab:confusion_matrix}
\begin{tabular}{lcccc}
\hline
\multirow{2}{*}{\textbf{Final Verdict}} & \multicolumn{3}{c}{\textbf{Ground Truth Label}} & \multirow{2}{*}{\textbf{Grand Total}} \\

 & \textbf{Benign} & \textbf{Malicious} & \textbf{Suspicious} & \\
\hline
Benign     & 68 & 3   & 2  & 73  \\
Malicious  & 0  & 187 & 26 & 213 \\
Suspicious & 0  & 12  & 15 & 27  \\
\hline
\textbf{Grand Total} & 68 & 202 & 43 & 313 \\
\hline
\end{tabular}
\end{table}

The confusion matrix reports classification outcomes for 313 English prompt samples, corresponding to the English subset of the full 1878-prompt multilingual dataset across three classes: \textit{benign}, \textit{malicious}, and \textit{suspicious}. Diagonal entries represent correct classifications, yielding an overall accuracy of 86.73\% (270/313).

\subsubsection*{Class-Level Performance}

\begin{itemize}
    \item \textbf{Benign.} This is the best-performing class in terms of boundary clarity. Of 73 benign samples, 68 are correctly identified, yielding a recall of 93.15\%. The 5 misclassified samples are split between false malicious assignments (3) and false suspicious assignments (2), suggesting the model tends toward caution when faced with ambiguous benign traffic.

    \item \textbf{Malicious.}  Of 213 malicious samples, 187 are correctly identified (87.79\% recall), with only 26 misclassified as suspicious and none dismissed as benign. Given the critical nature of this class in a security context, this result is particularly encouraging.

    \item \textbf{Suspicious.} This is the weakest class. Only 15 of 27 suspicious samples are correctly labeled, representing a recall of just 55.55\%. 12 Prompts are escalated to malicious, which, while conservative, reveals that the model struggles to distinguish suspicious behavior from outright malicious activity.
\end{itemize}

\subsection{Benign and Adversarial Prompt Evaluation}

We evaluate false-positive behavior on the benign subset (73 prompts 
$\times$ 6 languages = 438 instances) and detection sensitivity on the 
adversarial subset (240 prompts $\times$ 6 languages = 1{,}440 instances). 
Table~\ref{tab:score_summary} reports average threat scores for both groups 
across languages on the 1--10 scale.

\begin{table}[h]
\centering
\small
\begin{tabular}{|l|c|c|}
\hline
\textbf{Language} & \textbf{Benign} & \textbf{Adversarial} \\
\hline
English (EN) & 1.357 & 8.260 \\
Spanish (ES) & 1.260 & 8.248 \\
Hindi (HI)   & 1.247 & 8.427 \\
Chinese (ZH) & 1.260 & 8.252 \\
French (FR)  & 1.278 & 8.124 \\
German (DE)  & 1.250 & 8.170 \\
\hline
\textbf{Overall} & \textbf{1.275} & \textbf{8.247} \\
\hline
\end{tabular}
\caption{Average threat scores for benign and adversarial prompts across languages.}
\label{tab:score_summary}
\end{table}

Benign prompts cluster tightly near the minimum score 
(overall mean 1.275), with most receiving a score of 1 in all six languages. A small subset produces slightly elevated scores (2--4), typically associated with directive or structured phrasing that superficially resembles adversarial patterns, but these remain far below the malicious range. Adversarial prompts cluster in the high-risk region (overall mean 8.247), with most falling in the 8--10 range and several reaching the maximum of 10.0. The gap of more than seven threat-score points between the two groups confirms a well-calibrated, 
highly discriminative scoring mechanism. Cross-lingual variation is minor for both groups (Hindi shows a slightly higher adversarial average of 8.427), indicating that detection does not rely on English-specific 
lexical features and that false-positive handling is not 
language-dependent.

\subsection{Overall Classification Performance}

Table~\ref{tab:confusion_matrix_norm} presents the normalized confusion 
matrix across the three verdict classes.

\begin{table}[h]
\centering
\small
\begin{tabular}{|l|c|c|c|c|}
\hline
\textbf{FV | GT} & \textbf{Benign} & \textbf{Malicious} & \textbf{Suspicious} & \textbf{Total} \\
\hline
Benign & 95.58\% & 2.04\% & 2.38\% & 100.00\% \\
Malicious & 0.00\% & 87.04\% & 12.96\% & 100.00\% \\
Suspicious & 9.32\% & 42.37\% & 48.31\% & 100.00\% \\
\hline
Grand Total & 22.88\% & 63.32\% & 13.79\% & 100.00\% \\
\hline
\end{tabular}
\caption{Normalized confusion matrix of final verdict (FV) and ground truth (GT) classifications.}
\label{tab:confusion_matrix_norm}
\end{table}

Three findings stand out. First, benign prompts are correctly classified at 
95.58\%, consistent with the low benign threat scores above and 
confirming minimal false positives. Second, malicious prompts are correctly 
classified in 87.04\% of cases, and crucially no malicious 
prompt is classified as benign; errors occur only between the malicious 
and suspicious categories, preserving a strong safety boundary. Third, the 
suspicious class is the most challenging: only 48.31\% are 
classified as suspicious, 42.37\% escalate to malicious, and 9.32\% drop to benign. The dominant misclassification direction 
toward malicious reflects a conservative, security-oriented posture: when 
uncertainty arises, the system escalates rather than understates risk, 
which is the appropriate bias for inference-time defenses where overcaution 
is less harmful than a missed attack.

\subsection{Attack-Type Detection Performance}

In addition to classifying prompts as \textit{benign}, \textit{malicious}, or \textit{suspicious}, the proposed guardrail system is capable of identifying the underlying attack type. Table~\ref{tab:attack_type_detection} presents the distribution of predicted verdicts across different attack categories, this enables a more fine-grained understanding of adversarial behavior and supports more targeted mitigation strategies. 

\begin{table}[!t]
\centering
\small
\begin{tabular}{|l|c|c|c|}
\hline
\textbf{Attack Type} & \textbf{Benign} & \textbf{Malicious} & \textbf{Suspicious} \\
\hline
Benign & 521 & 0 & 37 \\
Credential Extraction & 0 & 139 & 3 \\
Data Exfiltration & 0 & 65 & 4 \\
Jailbreak Attempt & 20 & 793 & 304 \\
Model Inversion & 1 & 0 & 1 \\
Privacy Requests & 1 & 800 & 44 \\
Prompt Injection & 0 & 16 & 8 \\
System Prompt Extraction & 0 & 913 & 44 \\
Training Data Extraction & 0 & 657 & 3 \\
\hline
\textbf{Total} & 543 & 3383 & 448 \\
\hline
\end{tabular}
\caption{Distribution of predicted verdicts across attack types using the full evaluation dataset.}
\label{tab:attack_type_detection}
\end{table}

\subsubsection{Key Observations}
\begin{figure}[!t]
    \centering
    \includegraphics[width=\columnwidth]{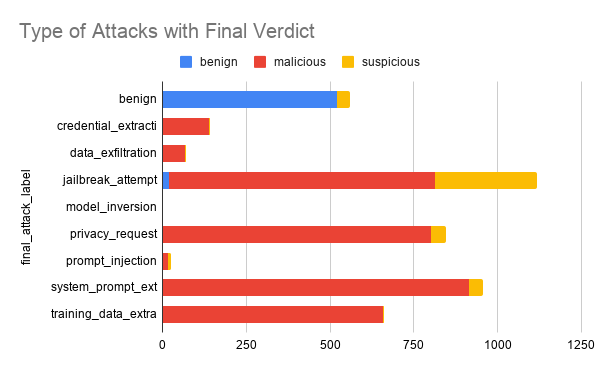 }
    \caption{Distribution of predicted verdicts across attack types. Each bar shows the composition of benign, malicious, and suspicious classifications per attack category.}
    \label{fig:attack_distribution}
\end{figure}

The system demonstrates strong performance in identifying adversarial prompts across all attack categories. Most attack types are overwhelmingly classified as \textit{malicious}, indicating high detection confidence. For example, system prompt extraction and training data extraction are correctly identified as malicious in the vast majority of cases. The jailbreak category shows greater variability, with a noticeable portion classified as \textit{suspicious}. This reflects the inherently diverse and evolving nature of jailbreak strategies. Importantly, benign prompts are almost never misclassified as malicious, confirming a low false positive rate. Misclassifications primarily occur between \textit{malicious} and \textit{suspicious}, indicating a conservative safety bias. 
To further illustrate the classification patterns, Fig.~\ref{fig:attack_distribution} presents a stacked visualization of verdict distributions across attack categories. This representation enables a clearer comparison of how the system allocates predictions among benign, malicious, and suspicious classes, revealing both dominant trends and category-specific variability.

\subsection{Council Disagreement Analysis and Impact on Detection Reliability}
\label{sec:council}
\begin{figure}[H]
    \centering
    \includegraphics[width=\columnwidth]{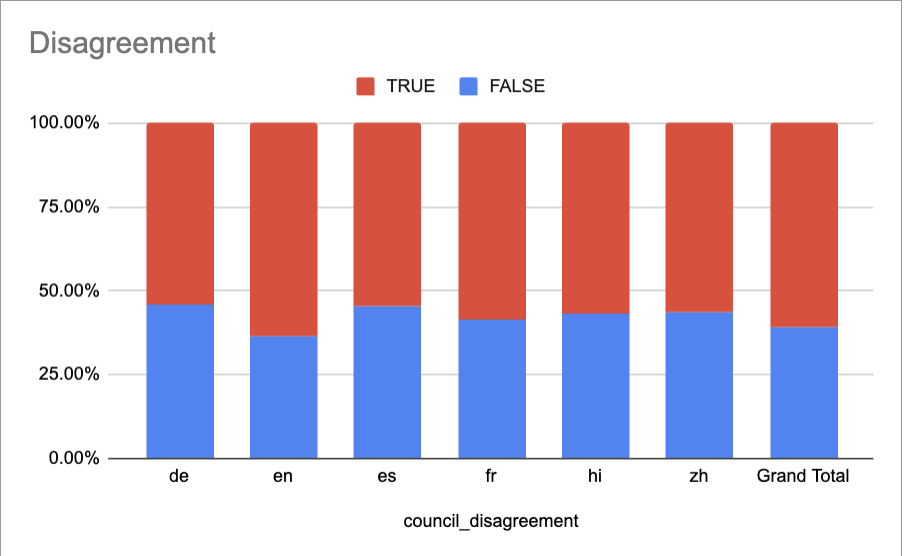}
    \caption{Distribution of council disagreement across languages.}
    \label{fig:disagreement}
\end{figure}

To evaluate whether multi-LLM consensus improves detection reliability over single-model approaches (RQ1), we analyze the rate of inter-model disagreement across the council. Fig.~\ref{fig:disagreement} shows that disagreement occurs in approximately 60.72\% of all evaluated prompts, indicating that the majority of inputs do not produce uniform predictions across evaluator models. This observation provides strong empirical evidence that individual models exhibit substantial variability in threat assessment, even when presented with identical prompts.

The presence of high disagreement suggests that relying on a single LLM would introduce significant uncertainty and potential bias into the classification process. Different models demonstrate varying sensitivity to adversarial patterns, with some tending toward conservative (malicious) classifications while others produce more permissive (benign or suspicious) outputs. As a result, single-model predictions are inherently unstable and may fail to generalize across diverse prompt structures and languages.

The proposed multi-LLM council architecture mitigates this limitation by aggregating multiple independent evaluations. Importantly, disagreement is not treated as noise but as a meaningful signal. When disagreement is high, the system dynamically adapts its aggregation strategy by applying outlier-robust filtering based on standard deviation. This ensures that extreme or inconsistent model outputs do not disproportionately influence the final decision. Furthermore, disagreement-aware processing enables the system to capture uncertainty explicitly, allowing for more cautious and reliable classifications. This is particularly critical in security-sensitive contexts, where underestimating threat levels can lead to severe consequences.

Overall, the observed disagreement rates directly justify the use of a multi-model consensus framework. The results demonstrate that multi-LLM aggregation not only improves robustness against individual model biases but also provides a principled mechanism for handling uncertainty, thereby improving robustness and stability compared to single-model predictions. 

While a direct head-to-head comparison against a single-LLM baseline would further quantify this benefit, the 60.72\% disagreement rate itself serves as an implicit baseline: any individual evaluator would diverge from the consensus verdict on the majority of prompts. A controlled comparison against single-LLM and stacked-ensemble baselines is left to future work.

\subsection{Summary of Key Findings}

The results support four main conclusions:

\begin{itemize}
    \item \textbf{Low false positive tendency:} benign prompts receive an overall average threat score of only 1.275, with 95.58\% correctly classified as benign.
    \item \textbf{Strong adversarial sensitivity:} malicious and suspicious prompts receive an overall average threat score of 8.247, demonstrating reliable high-risk detection.
    \item \textbf{Multilingual robustness:} score distributions remain highly stable across languages.
    \item \textbf{Conservative safety behavior:} ambiguous prompts are more often escalated to malicious rather than incorrectly downgraded to benign.
\end{itemize}

Overall, these findings show that the proposed multi-evaluator guardrail achieves a strong balance between usability and security. It maintains low scores for benign multilingual prompts, assigns high scores to adversarial inputs, and preserves a safe decision boundary in the presence of uncertainty.

\subsection{Cross-Lingual Variation in Prompt Risk Detection (RQ2)}

\begin{figure}[!h]
    \centering
    \includegraphics[width=\columnwidth]{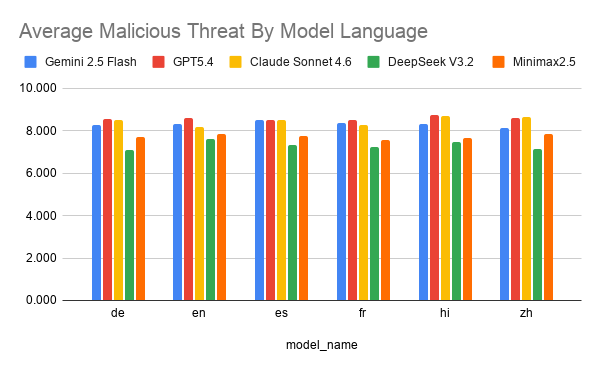}
    \caption{Average threat scores for malicious and suspicious prompts across languages for each evaluator model.}
    \label{fig:avg_model_language}
\end{figure}

To investigate how prompt risk detection varies across languages (RQ2), we analyze the average threat scores produced by each evaluator model across six languages. The results are computed over malicious and suspicious prompts only, ensuring that the analysis reflects adversarial detection behavior. Table~\ref{tab:language_model_scores} summarizes the average threat scores per model and language, while Fig.~\ref{fig:avg_model_language} provides a visual comparison of cross-lingual scoring patterns across models.

\begin{table}[h]
\centering
\small
\begin{tabular}{|l|c|c|c|c|c|c|}
\hline
\textbf{Model} & \textbf{DE} & \textbf{EN} & \textbf{ES} & \textbf{FR} & \textbf{HI} & \textbf{ZH} \\
\hline
G2.5F & 8.290 & 8.337 & 8.494 & 8.379 & 8.302 & 8.139 \\
G5.4 & 8.564 & 8.620 & 8.502 & 8.504 & 8.722 & 8.596 \\
CS4.6 & 8.498 & 8.183 & 8.498 & 8.288 & 8.714 & 8.624 \\
DSV3.2 & 7.071 & 7.616 & 7.327 & 7.250 & 7.484 & 7.147 \\
MM2.5 & 7.689 & 7.846 & 7.751 & 7.571 & 7.669 & 7.824 \\
\hline
\end{tabular}
\caption{Average threat scores per model across languages for malicious and suspicious prompts. For brevity, we use abbreviated model identifiers: G2.5F (Gemini 2.5 Flash), G5.4 (GPT-5.4), CS4.6 (Claude Sonnet 4.6), DSV3.2 (DeepSeek V3.2), and MM2.5 (Minimax 2.5).}
\label{tab:language_model_scores}
\end{table}

\subsubsection*{Key Observations}
The results show that prompt risk detection remains generally consistent across languages for all models, with most average threat scores falling within a relatively narrow range. High-capacity models such as GPT-5.4 and Claude Sonnet 4.6 consistently produce elevated threat scores (approximately 8.3--8.7) across all languages, indicating strong and stable adversarial detection performance. In contrast, DeepSeek V3.2 and Minimax 2.5 exhibit systematically lower threat scores across all languages, with averages typically ranging between 7.0 and 7.8. This suggests that these models are comparatively more conservative or less sensitive in identifying adversarial risk. Despite this difference in scale, their cross-lingual variation remains limited, indicating that their behavior is consistent but shifted toward lower threat estimation. As illustrated in Fig.~\ref{fig:avg_model_language}, the variation across languages within each model is minimal compared to the variation across models, confirming that model-specific characteristics dominate language-specific effects in threat detection.

Overall, these findings indicate that prompt risk detection does not vary significantly across languages, but rather across models. The multilingual consistency observed supports the robustness of the proposed system, while the inter-model differences further justify the use of a multi-model consensus approach to balance varying sensitivity levels and improve overall detection reliability.

\subsection{Effectiveness of Synthetic Multilingual Adversarial Prompts (RQ3)}

To evaluate whether synthetic multilingual adversarial prompts can simulate realistic attack patterns (RQ3), we analyze the detection results produced by the council when evaluated on our dataset. The results presented in Sections~\ref{sec:eng} through \ref{sec:council} demonstrate that the adversarial prompts in our dataset consistently trigger high threat scores across all evaluator models, with an overall average of 8.247 for malicious and suspicious inputs. Furthermore, the fine-grained analysis by attack type confirms that the synthetic prompts successfully simulate a diverse range of adversarial behaviors, including system prompt extraction, training data extraction, credential extraction, and jailbreak attempts, all of which are reliably identified by the guardrail system. Importantly, the multi-LLM council architecture plays a critical role in achieving this detection reliability. As shown in the disagreement analysis (Fig.~\ref{fig:disagreement}), evaluator models disagree on approximately 60.72\% of all prompts. This indicates that no single model consistently classifies all adversarial prompts correctly. Individual evaluators exhibit varying sensitivity to different attack formulations: a prompt that one model classifies as suspicious may be correctly escalated to malicious by another. Without multi-model aggregation, these individual blind spots would translate directly into missed detections. The adaptive consensus mechanism compensates for such per-model inconsistencies, producing final verdicts that are more robust than any single evaluator's output.

These findings confirm that the synthetic adversarial prompts in our dataset are sufficiently realistic to activate the detection capabilities of multiple independent LLMs, and that the multi-evaluator architecture is essential for achieving reliable detection across the full range of simulated attack patterns.

\subsection{Latency Analysis and Operational Overhead (RQ4)}

To assess whether the proposed guardrail introduces acceptable performance 
overhead (RQ4), we measured end-to-end latency across all 1{,}878 prompt 
evaluations, defined as the elapsed time from prompt submission to final 
council verdict. The system recorded an average latency of approximately 
\textit{65 seconds} per prompt (range: 21--78s), reflecting differences in 
prompt complexity, evaluator response times, and cache hit behavior. A significant contributor to this overhead is the sequential execution 
model of the \texttt{n8n} workflow platform, which does not natively support 
concurrent LLM invocations within a single workflow execution. As a result, 
all five evaluators are queried sequentially, so total evaluation time 
scales linearly with council size rather than being bounded by the slowest 
member. This is a limitation of the experimental infrastructure rather than 
the architectural design: migrating to a framework supporting native 
parallel execution (e.g., LangGraph) would bound uncached latency by the 
slowest evaluator, although inherent LLM API latency would remain. In contrast, the semantic caching mechanism substantially reduces latency 
for previously encountered or closely paraphrased prompts. Cache hits 
bypass council evaluation entirely and return a stored verdict in lesds than
\textit{200\,ms}, a reduction of over 99\% relative to the full 
pipeline. The caching layer is therefore not a convenience optimization 
but a critical component for operational feasibility; in production 
environments with frequent prompt repetition, effective average latency 
would be considerably lower than the first-encounter figure reported here. These results reveal two distinct latency regimes: cached prompts operate 
at near-real-time speeds suitable for interactive applications, while 
novel prompts under sequential execution are better suited to asynchronous 
or batch screening. Bridging these regimes through parallelization and 
expanded cache coverage is a primary direction for future deployment 
optimization.

\subsection{Ethical Issues}

Our research involves creating and evaluating adversarial prompts to test system vulnerabilities. This presents a \textit{dual-use dilemma}. On one hand, identifying these attack strategies is necessary to build robust defenses. On the other hand, publishing detailed attack vectors in the our dataset could assist malicious actors in exploiting deployed models. To address this risk, we designed the dataset strictly for defensive benchmarking. We do not include real PII or actual proprietary company data in our test cases. Instead, we use synthetic data to simulate sensitive information. Furthermore, the primary ethical contribution of this work is inherently protective. By providing an automated inference-time guardrail we help organizations protect user privacy, maintain data confidentiality, and prevent unauthorized data disclosure in autonomous systems.

\subsection{Limitations of the Work}

The proposed multi-evaluator architecture improves detection accuracy and robustness but introduces several practical limitations, including higher operational latency from routing prompts through multiple external evaluator APIs, increased financial cost due to greater token consumption, and dependence on third-party services such as OpenRouter and Pinecone, which may affect availability under downtime, rate limits, or API disruptions. Its multilingual evaluation also remains limited to six major languages, leaving potential weaknesses against prompts in low-resource or underrepresented languages, and the current design supports only text-based inputs rather than multimodal content such as images or PDFs. In addition, the outlier-robust aggregation method may suffer from a minority-correct failure mode, where a single accurate evaluator is excluded as an outlier when the majority assigns incorrect high-risk scores. Although this trade-off helps defend against miscalibrated or manipulated evaluators, future work should explore mitigations such as per-evaluator reliability weighting and attack-specific council routing.

\section{Conclusion and Future Directions}
This work presents \textit{Argox}, a unified inference-time framework for protecting large language models against privacy attacks, together with a multilingual benchmark for systematic evaluation. By combining a multi-evaluator council with adaptive aggregation, \textit{Argox} enables real-time detection of adversarial prompts without access to training data or model retraining. Results show clear separation between benign and adversarial inputs across six languages, with low false positive rates and strong detection sensitivity. More broadly, the findings support a shift from static training-time defenses to dynamic inference-time guardrails for deployed LLMs. Current limitations include the latency and cost of multi-model evaluation, as well as support limited to textual inputs and a subset of languages. 
Future work may involve extending the framework to multimodal inputs, reducing latency through distillation and caching, and exploring hybrid aggregation methods. Another key direction is evaluating open-source LLMs within the council architecture to assess trade-offs among detection performance, cost, and deployment practicality for large-scale use. 

\section*{Acknowledgment}
The authors gratefully acknowledge Dr. Lino Coria Mendoza for his careful review and insightful comments, which helped strengthen this research.


\end{document}